\documentclass[pdflatex,sn-mathphys-num]{sn-jnl}

\usepackage{graphicx}%
\usepackage{multirow}%
\usepackage{amsmath,amssymb,amsfonts}%
\usepackage{amsthm}%
\usepackage{mathrsfs}%
\usepackage[title]{appendix}%
\usepackage{xcolor}%
\usepackage{textcomp}%
\usepackage{manyfoot}%
\usepackage{booktabs}%
\usepackage{algorithm}%
\usepackage{algorithmicx}%
\usepackage{algpseudocode}%
\usepackage{listings}%

\usepackage{xeCJK}

\makeatletter
\newcommand{\cofirstmark}{%
  \g@addto@macro\artauthors{$^{\dagger}$}%
}
\makeatother

\theoremstyle{thmstyleone}%
\theoremstyle{thmstyletwo}%

\theoremstyle{thmstylethree}%

\begin{document}


\title[
Enhanced Background Rejection and Direction Reconstruction for LHAASO-WCDA Using Physics-Guided Deep Learning]{
Enhanced Background Rejection and Direction Reconstruction for LHAASO-WCDA Using Physics-Guided Deep Learning}







\author[1]{\fnm{Bingke} \sur{Zhu}}
\cofirstmark

\author[1,2]{\fnm{Xiaoxiao} \sur{Wang}}
\cofirstmark

\author[3,4]{\fnm{Shicong} \sur{Hu}}
\cofirstmark

\author[3,4]{\fnm{Yunxiang} \sur{Bai}}

\author[1]{\fnm{Yingying} \sur{Chen}}

\author[1,2,5]{\fnm{Jinqiao} \sur{Wang}}

\affil[1]{\orgdiv{Institute of Automation},
\orgname{Chinese Academy of Sciences},
\orgaddress{\city{Beijing}, \country{China}}}

\affil[2]{\orgname{Zhongke Zidong Taichu (Beijing) Technology Co., Ltd.},
\orgaddress{\city{Beijing},
\country{China}}}

\affil[3]{\orgname{State Key Laboratory of Particle Astrophysics \& Experimental Physics Division \& Computing Center, Institute of High Energy Physics, Chinese Academy of Sciences},
\orgaddress{\city{Beijing}, \country{China}}}

\affil[4]{\orgname{Tianfu Cosmic Ray Research Center},
\orgaddress{\city{Sichuan}, \country{China}}}

\affil[5]{\orgname{Wuhan Artificial Intelligence Research Institute},
\orgaddress{\city{Wuhan}, \country{China}}}

\begingroup
\renewcommand{\thefootnote}{}
\footnotetext{
\noindent
\textsuperscript{\(\dagger\)}\ %
These authors contributed equally to this work.

\par\smallskip\noindent

\textbf{Emails:}
\nolinkurl{bingke.zhu@nlpr.ia.ac.cn} (Bingke Zhu);
\nolinkurl{wangxiaoxiao@taichu.ai} (Xiaoxiao Wang);
\nolinkurl{hushicong@ihep.ac.cn} (Shicong Hu);
\nolinkurl{baiyx@ihep.ac.cn} (Yunxiang Bai);
\nolinkurl{yingying.chen@nlpr.ia.ac.cn} (Yingying Chen);
\nolinkurl{jqwang@nlpr.ia.ac.cn} (Jinqiao Wang).

\par\smallskip\noindent

This work was supported by Beijing Natural Science Foundation (L2602206), in part by the Strategic Priority Research Program of Chinese Academy of Sciences under Grant XDA04080400; National Natural Science Foundation of China (No. 62276260, 62472423); LHAASO Digital and Intelligent Upgrade Project (No. 2406-000000-04-02-694150).
}
\endgroup




\abstract{
Very-high-energy gamma rays are important probes of the origin, acceleration and propagation of high-energy cosmic rays. Traditional gamma-ray/hadron separation and direction reconstruction methods for ground-based water Cherenkov detector arrays rely on hand-engineered features and empirical selections, limiting their use of hit-level shower information. We develop LHAASO-MoE, a physics-guided deep learning model that incorporates spatial hit relationships, region-specific shower features, and energy-reconstruction information. Using simulated LHAASO-WCDA data, we systematically evaluate its performance. LHAASO-MoE improves background rejection by about a factor of 2.5 and the angular resolution by factors of 1.6–2.0 relative to the traditional method, while maintaining stable performance for showers with cores inside and outside the array. To the best of our knowledge, this is the first demonstration that physics-guided AI can deliver such a substantial performance and sensitivity gain in the very-high-energy regime from about 100 GeV to tens of TeV. These improvements are expected to substantially enhance the survey sensitivity of LHAASO-WCDA, which is crucial for discovering and studying very-high-energy emission from astrophysical sources and, in particular, for advancing time-domain astronomy.


}




\global\equalcontfalse
\maketitle

\section{Introduction}

Very-high-energy 
(VHE)
gamma rays are a form of electromagnetic radiation composed of high-energy photons, typically with energies above approximately 100\,GeV. They are mainly produced through extreme physical processes in the Universe, such as high-energy particle acceleration and particle interactions. Since gamma rays are electrically neutral, their propagation is largely unaffected by magnetic fields, allowing them to directly trace the locations of high-energy astrophysical sources. In the field of high-energy astrophysics, gamma-ray observations have become an essential tool for discovering new high-energy astrophysical sources \cite{Cao_Ultrahigh-energy_2021}, investigating particle acceleration mechanisms in extreme astrophysical environments, and exploring the origin of cosmic rays \cite{Devin:2024xpv}.

Ground-based air-shower observatories \cite{Funk_2015}, which are widely used in 
VHE
gamma-ray astronomy, including water Cherenkov detector arrays and particle detector arrays, cannot directly detect incident high-energy gamma-ray photons. Instead, they measure the secondary particle showers produced by the interactions between gamma rays and the atmosphere. 
By analyzing the spatial and temporal distributions of these secondary shower particles, researchers can identify gamma-ray-induced showers against a large hadronic background, and reconstruct the arrival directions of the primary gamma rays, thereby improving the sensitivity to gamma-ray sources. 
However, the overwhelming dominance of cosmic ray background \cite{albert2024performancehawcobservatorytev} makes effective $\gamma$/hadron separation difficult. Moreover, ground-based detectors can only sample a fraction of the secondary particles reaching the ground, while intrinsic fluctuations in the development of individual air showers lead to variations in the observed particle distributions. These factors complicate the discrimination between gamma-ray and hadron-induced showers. Meanwhile, the limited spatial and temporal sampling of the shower front poses challenges for accurately reconstructing the arrival directions of primary gamma rays. 
Therefore, improving gamma-ray detection sensitivity and enabling subsequent physical analyses require $\gamma$/hadron classification and direction reconstruction methods that fully exploit hit-level shower information and air-shower physics priors, while achieving strong background rejection and stable direction reconstruction across different shower energies and core positions.

To suppress noise and anomalous signals, traditional approaches often rely on restrictive selection criteria \cite{Abeysekara_2013}, which can inadvertently exclude potentially informative hits; moreover, their performance depends on empirical parameter optimization and tuning processes \cite{Abeysekara_2017,Zeng:2025nqo}. In particular, traditional background rejection methods rely heavily on hand-crafted physical features and empirically tuned selection criteria \cite{Aharonian_Performance_2021}. Similarly, traditional direction reconstruction methods estimate the arrival direction by fitting a predefined shower-front model \cite{disciascio2003studyangularresolutionargoybj, Bartoli_2013}, which may not fully capture the complex, asymmetric, and non-planar structure of real shower fronts and can therefore introduce mismatches with the actual shower development. This limitation becomes especially severe when the shower core is near the edge of or outside the array, where detectors can obtain only limited information that is less consistent with the assumed model, thereby degrading direction reconstruction performance.

With the rapid development of deep learning techniques, they have been widely applied to various tasks in high-energy physics and have achieved remarkable success. For example, in neutrino physics, deep convolutional neural networks (CNNs) have been employed for background suppression tasks \cite{Kekic_Demonstration_2021}. In dark matter detection experiments, machine learning approaches, including CNNs and random forests (RFs), have been applied to rare signal identification \cite{meyer2024first}. Furthermore, in experiments at the Large Hadron Collider (LHC), Transformer-based jet tagging methods have demonstrated the capability of exploiting particle-level information to classify complex jet structures \cite{qu2024particletransformerjettagging}.
In the field of ground-based gamma-ray astronomy, deep learning techniques have also been increasingly applied to air-shower event analysis. For observations from Imaging Atmospheric Cherenkov Telescopes (IACTs), previous studies have utilized deep learning architectures, including CNNs and recurrent neural networks (RNNs), to analyze Cherenkov images and achieve $\gamma$/hadron classification as well as direction reconstruction, showing improved hadronic background rejection performance compared with traditional approaches \cite{Shilon_2019,parsons2020background,spencer2021deep}. For large-scale ground-based particle detector arrays, the LHAASO collaboration investigated event classification in KM2A data using graph convolutional networks (GCNs) \cite{jin2019classifying}, while the HAWC collaboration explored the application of neural networks for air-shower energy reconstruction \cite{albert2024performancehawcobservatorytev}.
However, most existing deep learning models rely on end-to-end data-driven learning strategies, where feature extraction is primarily optimized using large amounts of observational or simulated data, while explicit physical priors related to air-shower development are rarely incorporated. Therefore, developing physics-guided deep learning models capable of effectively learning comprehensive representations of complex air-shower signals remains an important and challenging research direction.

Based on the intrinsic spatial structures, particle population characteristics, and energy-related information of air showers, we propose LHAASO-MoE, a physics-guided Transformer model. By introducing Rotary Position Embedding (RoPE) to model the relative spatial relationships among hits, the model is able to learn the spatial topology of air showers. The Mixture-of-Experts (MoE) mechanism is further incorporated to capture the differences among various particle populations and shower patterns, thereby improving the model's generalization capability. In addition, an auxiliary energy reconstruction task is introduced to leverage energy information as a physical constraint, encouraging the model to learn more physically meaningful feature representations. By integrating physical priors with deep learning techniques, LHAASO-MoE achieves promising performance across multiple downstream tasks.

This paper is organized as follows. Section \ref{sec:data} describes the simulated datasets used for model training and evaluation. Section \ref{sec:method} introduces the model input and architecture. Section \ref{sec:exp} assesses LHAASO-MoE performance in background rejection, and direction reconstruction using simulated data.
Finally, Section \ref{sec:conclu} summarizes the main findings and conclusions of this work, and discusses the current limitations of the model and potential directions for future improvements.

\section{LHAASO-WCDA data}\label{sec:data}

\begin{figure}
    \centering
    \includegraphics[width=1.0\linewidth]{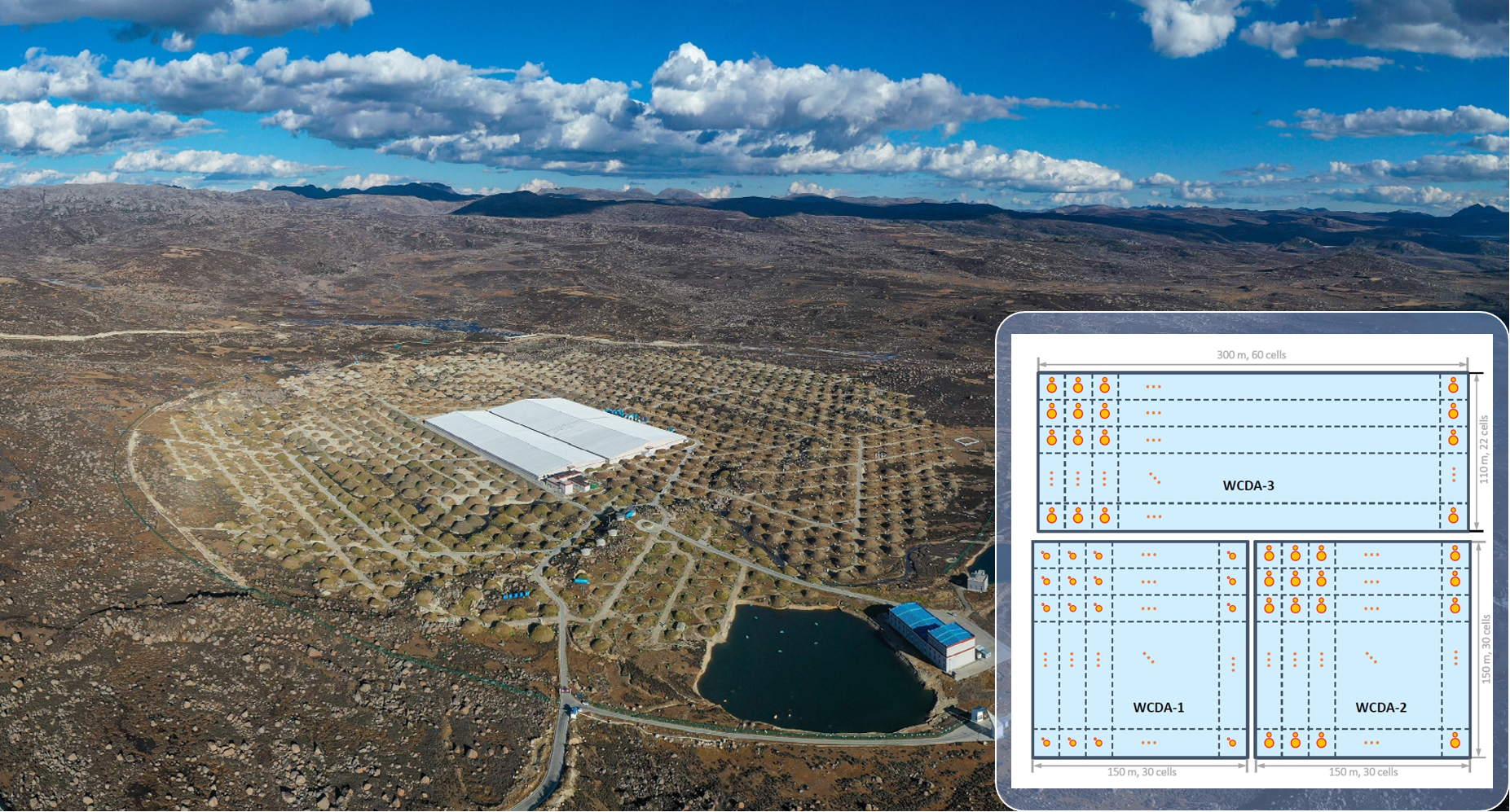}
    \caption{The bird's-eye view of the LHAASO site. The white rectangular area is the LHAASO-WCDA. The inset shows the layout of the LHAASO-WCDA detector.}
    \label{fig:wcda_layout}
\end{figure}

The LHAASO-WCDA \cite{Ma_2022} consists of 3,120 ($60\times52$) water Cherenkov detector cells (WCDs), with each cell covering an area of $5\times5\,\rm{m^2}$ as shown in Figure ~\ref{fig:wcda_layout}. Among them, 1,800 WCDs are arranged into two detector arrays, each with an area of  $150\times150\,\rm{m^2}$. The third array covers an area of  $300\times110\,\rm{m^2}$. These three arrays are combined to form an overall rectangular layout. These design features make LHAASO-WCDA the most sensitive survey-type detector array in the energy range from 100 GeV to several tens of TeV.
The simulated LHAASO-WCDA dataset used in this work follows the methods described in \cite{Aharonian_Performance_2021}. Extensive air-shower events were generated using CORSIKA v7.5000 \cite{Heck:1998vt}. The EPOS-LHC \cite{PhysRevC.92.034906} and FLUKA \cite{osti_21055002} models were adopted to describe high-energy and low-energy hadronic interactions, respectively, with a transition energy of 100 GeV. The zenith angle range of simulated events was set to 0-70$^\circ$.
For cosmic-ray background simulations, five representative components, including Proton, He, C-N-O, Mg-Al-Si, and Fe, were considered. The primary energy ranges were set to 10\,GeV--1\,PeV for Proton and He, and 100\,GeV--1\,PeV for the remaining three components. The primary energy range of gamma-ray events is 1\,GeV--1\,PeV.


Table \ref{tab:datainfo} summarizes the number of events in the dataset. The dataset is divided into training and validation sets, which are used for model optimization and performance evaluation, respectively. 
Both datasets 
are further split into subsets according to $N_{\rm{hit}}$ \cite{Aharonian_Performance_2021}, the number of fired detector cells, which is used as a conventional energy estimator and is positively correlated with the primary energy. 
Note that this subdivision of the training datasets is intended only to illustrate the imbalanced energy distribution of the training samples and is not used during model optimization, whereas the validation datasets are subdivided to evaluate model performance across different energy ranges.


\begin{table}[h]
\caption{Number of events in each dataset across different $N_{\rm hit}$ bins.}\label{tab:datainfo}
\begin{tabular*}{\textwidth}{@{\extracolsep\fill}lccccc}
\toprule [1pt]
 $N_{\rm hit}$   & [0,100)&[100,180) &[180,280) & [280,500)\\
\midrule [0.3pt]

$\rm TrainSet_{b}$ &3,197,942 &2,517,910 & 1,219,765 & 917,993\\
$\rm TrainSet_{\gamma}$ &2,956,978 &2,300,673 & 1,032,289 & 778,797\\        
\midrule [0.3pt]

$\rm ValidSet_{b}$ & - & 629,720& 305,350 &229,503\\
$\rm ValidSet_{\gamma}$  & -   & 574,553 & 258,407 & 194,687\\
$\rm ValidSet_{\gamma}in $ &- & 422,314 & 179,331 & 128,318 \\
$\rm ValidSet_{\gamma}out$ &- & 152,239 &  79,076&  66,369 \\
\midrule [0.3pt]

$\rm ValidSet_{b}^+$ &-& 3,145,163  & 1,525,793 & 1,149,046 \\
\midrule [1pt]

 $N_{\rm hit}$   & [500,700)  & [700,1100) & [1100,1600) & [1600,2500) \\
\midrule [0.3pt]

$\rm TrainSet_{b}$ & 289,697&234,275 &115,550 &85,197 \\
$\rm TrainSet_{\gamma}$ &258,473 &218,355 &115,606 & 90,798 \\        
\midrule [0.3pt]

$\rm ValidSet_{b}$ & 72,663 &58,550 &28,606& 21,195\\
$\rm ValidSet_{\gamma}$  & 65,052  &55,241 &28,916 & 22,611\\
$\rm ValidSet_{\gamma}in $ & 39,875 &  30,178 &  13,649 &  10,071\\
$\rm ValidSet_{\gamma}out$ &  25,177&  25,063&  15,267&  12,540 \\
\midrule [0.3pt]
$\rm ValidSet_{b}^+$ & 363,162  &  293,842 & 143,673  & 106,076  \\
\botrule
\end{tabular*}
\footnotetext{
Note: The $\rm{TrainSet}_b$ and $\rm{TrainSet}_\gamma$ datasets are used to train the model, while $\rm{ValidSet}_b$ and $\rm{ValidSet}_\gamma$ are used to evaluate its performance.
For direction reconstruction evaluation, $\rm{ValidSet}_\gamma$ is further divided into two subsets, $\rm{ValidSet}_\gamma in$ and $\rm{ValidSet}_{\gamma}out$, according to whether the true shower core is located inside or outside the WCDA array, respectively.
To improve the statistical stability of the background rejection evaluation, an additional background event dataset, $\rm{ValidSet}_b^+$, is introduced. This dataset is used only for evaluating background rejection and is excluded from the ablation study.
}

\end{table}

\section{AI model and method}\label{sec:method}
\subsection{Input Features}
Before being fed into the neural network, several preprocessing steps are performed. The sine and cosine values of the zenith and azimuth angles reconstructed by the traditional method, together with event-level features including 
$N_{\rm hit}$, traditional $\gamma$/hadron classification parameters PINCness \cite{Abeysekara_2017}, and Compactness \cite{Abeysekara_2017}, are combined with the hit-level information (charge, time and position) to construct the model input. PINCness and Compactness are the traditional parameters to suppress cosmic-ray background. The input is represented as a three-dimensional image with a size of $60 \times 52 \times 13$. 
The first two dimensions correspond to the horizontal and vertical detector dimensions of the LHAASO-WCDA array, while the third represents the 13 input features.

\subsection{Model Architecture}


\begin{figure}
    \centering
    \includegraphics[width=1\linewidth]{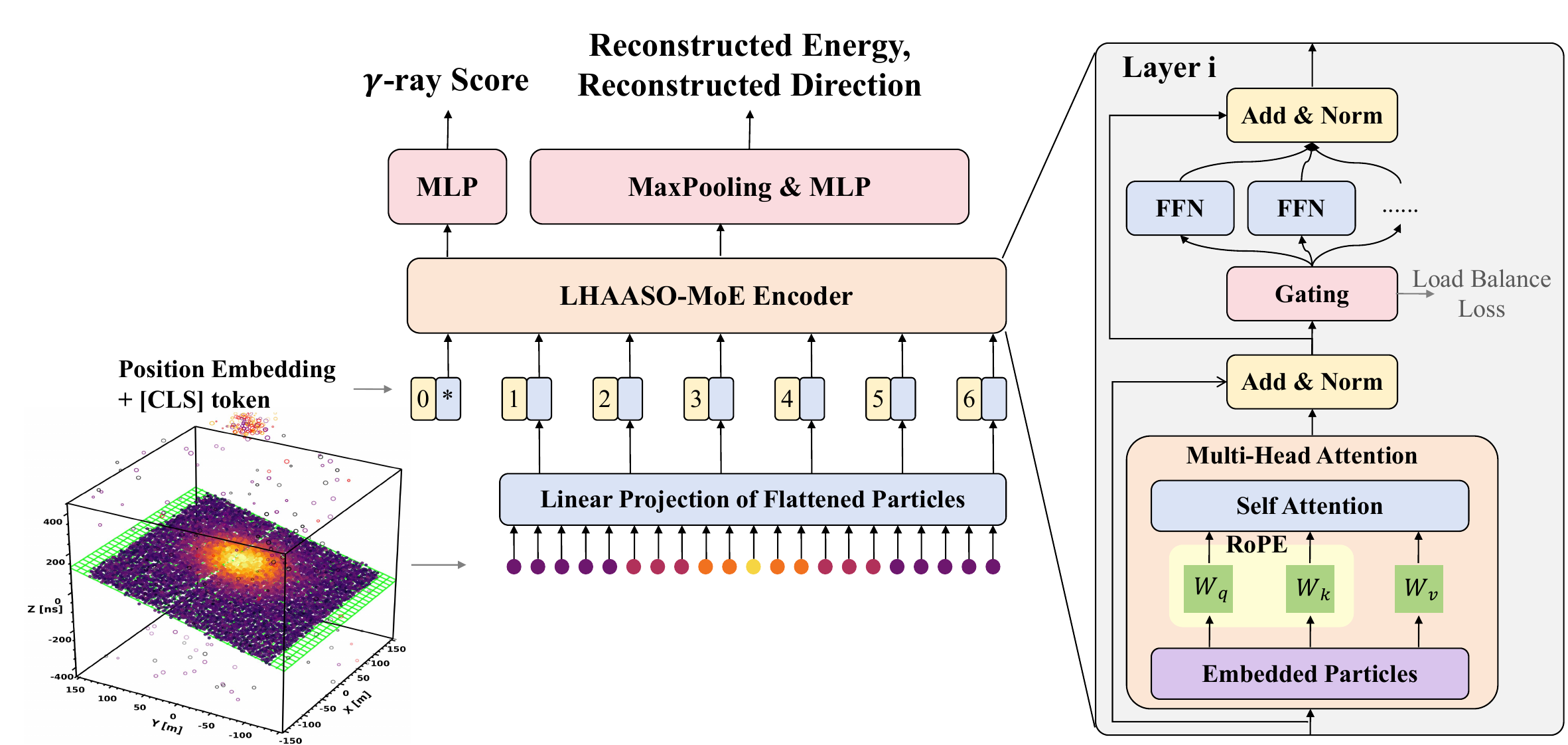}
    \caption{The framework of LHAASO-MoE. 
    Each event is tokenized and processed by Transformer incorporating RoPE and MoE. The \texttt{[CLS]} token is used for background rejection, while the remaining token features are used for energy and direction reconstruction.
    }
    \label{fig:framwork}
\end{figure}

LHAASO-MoE is developed based on the Base Model by incorporating three key components. The overall architecture of LHAASO-MoE is illustrated in Figure~\ref{fig:framwork}. In this section, 
we describe the Base Model and its individual components. 
Detailed descriptions of the design and implementation of these components are provided in Appendix Section \ref{apdx:modelarc}, while their effectiveness is evaluated through ablation studies, with the corresponding results presented in Appendix Section \ref{apdx:ablation}.

\textbf{Base Model}. The base model is developed with modifications to the Vision Transformer \cite{DBLP:conf/iclr/DosovitskiyB0WZ21} to accommodate the detector layout and data. Considering that the input has a size of $60\times52\times13$, whose spatial dimensions are substantially smaller than those of natural images, each spatial location is directly represented as a token, and a 3-layer Transformer is employed for subsequent feature extraction. For detector cells that are not hit, a fixed $\mathrm{emb_{mask}}$ is used as the representation of the corresponding tokens. The 3120 input tokens are then concatenated with the \texttt{[CLS]} token to form a sequence of 3121 tokens, which is fed into the Transformer for feature processing. The token corresponding to the \texttt{[CLS]} token  is used for the background rejection task, while the remaining 3120 tokens are used for the reconstruction task.

\textbf{Rotary Position Embedding}. Hits generated by an extensive air shower are not independent observations. The physical meaning of each hit is determined not only by its intrinsic response features but also by its spatial context and relative relationships with other hits in the shower. These spatial correlations encode important information about the shower development. 
Therefore, modeling the relative positional relationships among hits is essential for capturing the spatial structure of the shower at the hit level.
Since the LHAASO-WCDA detector cells are approximately arranged in a two-dimensional grid \cite{Ma_2022}, the spatial coordinates of hits can be naturally mapped into a two-dimensional representation. Accordingly, we introduce the two-dimensional Rotary Position Embedding (2D RoPE) \cite{heo2024rotary} to incorporate relative positional information among hits into the self-attention mechanism, enabling the model to learn  expressive hit embeddings.

\textbf{Mixture-of-Experts}. Previous studies based on LHAASO-KM2A \cite{Aharonian_2021} and HAWC \cite{MoralesSoto2019TheLD} have demonstrated that the particle distribution of extensive air showers at the ground level exhibits a clear radial dependence, which is commonly described by the lateral distribution function (LDF). Detector responses at different radial regions with respect to the shower core contain distinct information about shower development. 
For example, the core region is characterized by a high particle density, whereas the peripheral regions contain information about the lateral extension of the shower.
Therefore, extensive air-shower events naturally contain heterogeneous spatial patterns. After incorporating RoPE, each hit representation contains not only its intrinsic response features but also spatial positional information within the entire shower footprint. Considering the spatial heterogeneity of extensive air showers, hits from different regions may exhibit distinct latent physical patterns. Therefore, we further introduce a Mixture-of-Experts (MoE) module, where different experts can adaptively learn diverse spatial feature representations of air-shower events.

\textbf{Auxiliary Energy Reconstruction Task}. The primary energy of an extensive air shower is closely related to its development in the atmosphere and determines observable properties at the ground level, such as the shower size, hit multiplicity, and lateral particle distribution \cite{ALFARO2022166984}. These energy-dependent characteristics also contain information related to the primary particle type due to the different interaction mechanisms of gamma rays and hadronic cosmic rays. Therefore, we introduce energy reconstruction as an auxiliary task to provide additional physical constraints, encouraging the network to learn physically informative representations of air showers. 



\section{Performance}\label{sec:exp}

\subsection{Background Rejection}

\begin{figure}
    \centering
    \includegraphics[width=1\linewidth]{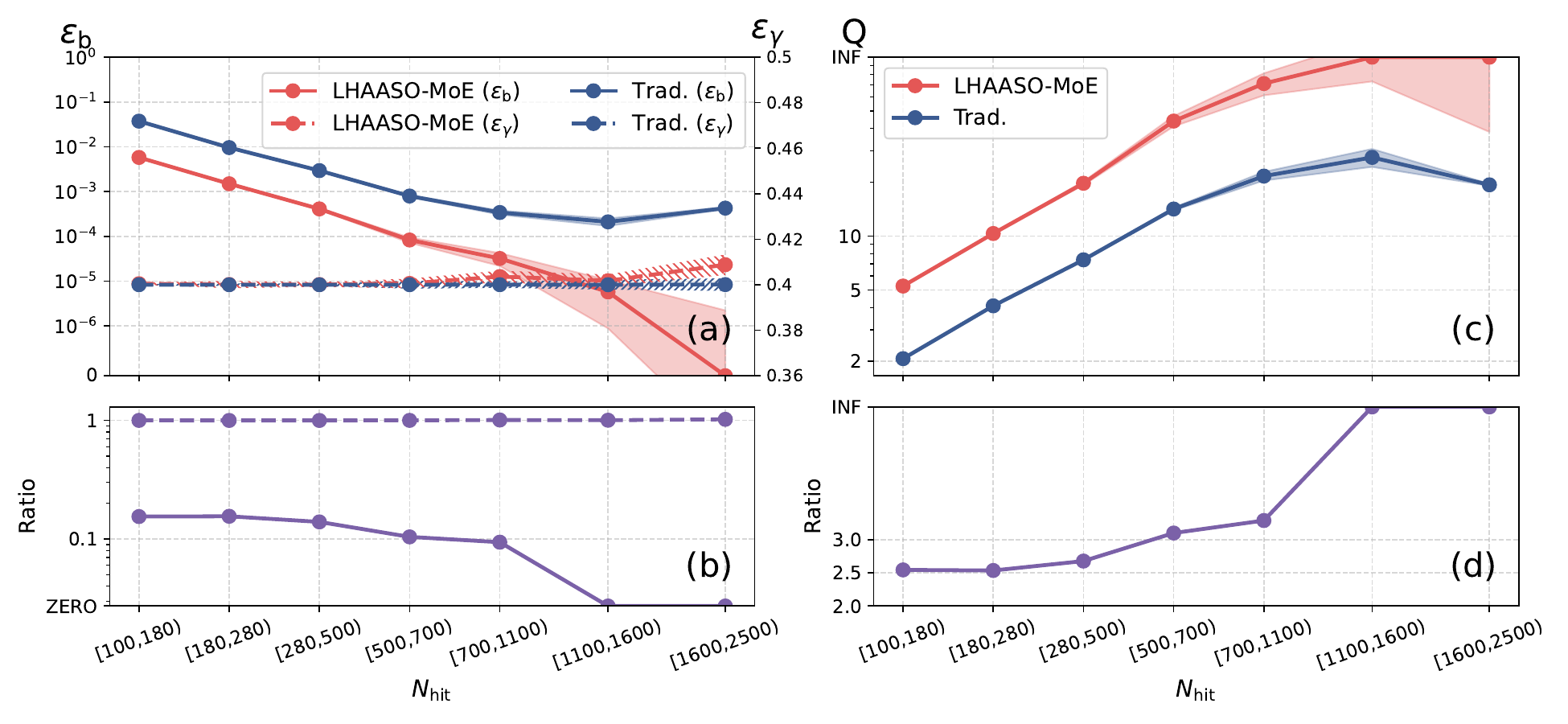}
    \caption{
    The background rejection performance of LHAASO-MoE across different $N_{\rm hit}$ segments: 
    (a) $\epsilon_{\gamma}$ and $\epsilon_{\rm b}$. 
    (b) Ratios of $\epsilon_{\gamma}$ (LHAASO-MoE/Trad.) and $\epsilon_{\rm b}$ (LHAASO-MoE/Trad.). 
    (c) $Q$-factors. 
    (d) $Q$ factor ratio (LHAASO-MoE/Trad.). 
    }
    \label{fig:gp_theta_Q}
\end{figure}


To quantify the improvement in background rejection power, the $Q$-factor is adopted, $Q=\epsilon_{\gamma}/\sqrt{\epsilon_{\rm b}}$, where $\epsilon_{\gamma}$ is the gamma-ray retention ratio and $\epsilon_{\rm b}$ is the cosmic-ray retention ratio. For a credible comparison between the traditional method (PINCness) and the deep learning method, we optimized the $Q$‑factor for each method in each $N_{\rm hit}$ bin by tuning its respective threshold (PINCness or $\gamma$-ray score) under the condition of a gamma retention efficiency $\ge40$\%. 
Given the limited statistics and the very low cosmic-ray survival fraction in high-$N_{\rm hit}$ bins, we label the corresponding $Q$‑factor and ratio as ``INF'' when the $Q$-factor exceeds 100 and corresponding ratio as ``ZERO'', owing to the large statistical uncertainties.
The fluctuations of $\epsilon_{\mathrm{b}}$, $\epsilon_{\gamma}$, and the $Q$-factor
are represented by the shaded bands corresponding to the standard deviations obtained from 10 bootstrap trials. The background rejection performance is summarized in Figure~\ref{fig:gp_theta_Q}.

Figure~\ref{fig:gp_theta_Q} compares LHAASO-MoE with the traditional method (Trad.) 
across different $N_{\mathrm{hit}}$ ranges. 
Figures~\ref{fig:gp_theta_Q}(a,b) show that LHAASO-MoE substantially reduces $\epsilon_{\mathrm{b}}$ while maintaining a comparable $\epsilon_{\gamma}$ of approximately 40\%.
The corresponding $\epsilon_{\mathrm{b}}$ differs by about one order of magnitude between the two methods.
The $Q$-factor distributions in  Figure~\ref{fig:gp_theta_Q}(c,d) further demonstrate that the $Q$-factor of LHAASO-MoE increases continuously with $N_{\mathrm{hit}}$ and exceeds 5 even in the lowest-$N_{\mathrm{hit}}$ interval,  with an overall improvement of more than a factor of 2.5 relative to the traditional method. 
These results indicate that LHAASO-MoE achieves strong background suppression while preserving  a substantial fraction of $\gamma$-ray events.

\subsection{Direction Reconstruction}
\begin{figure}
    \centering
    \includegraphics[width=1\linewidth]{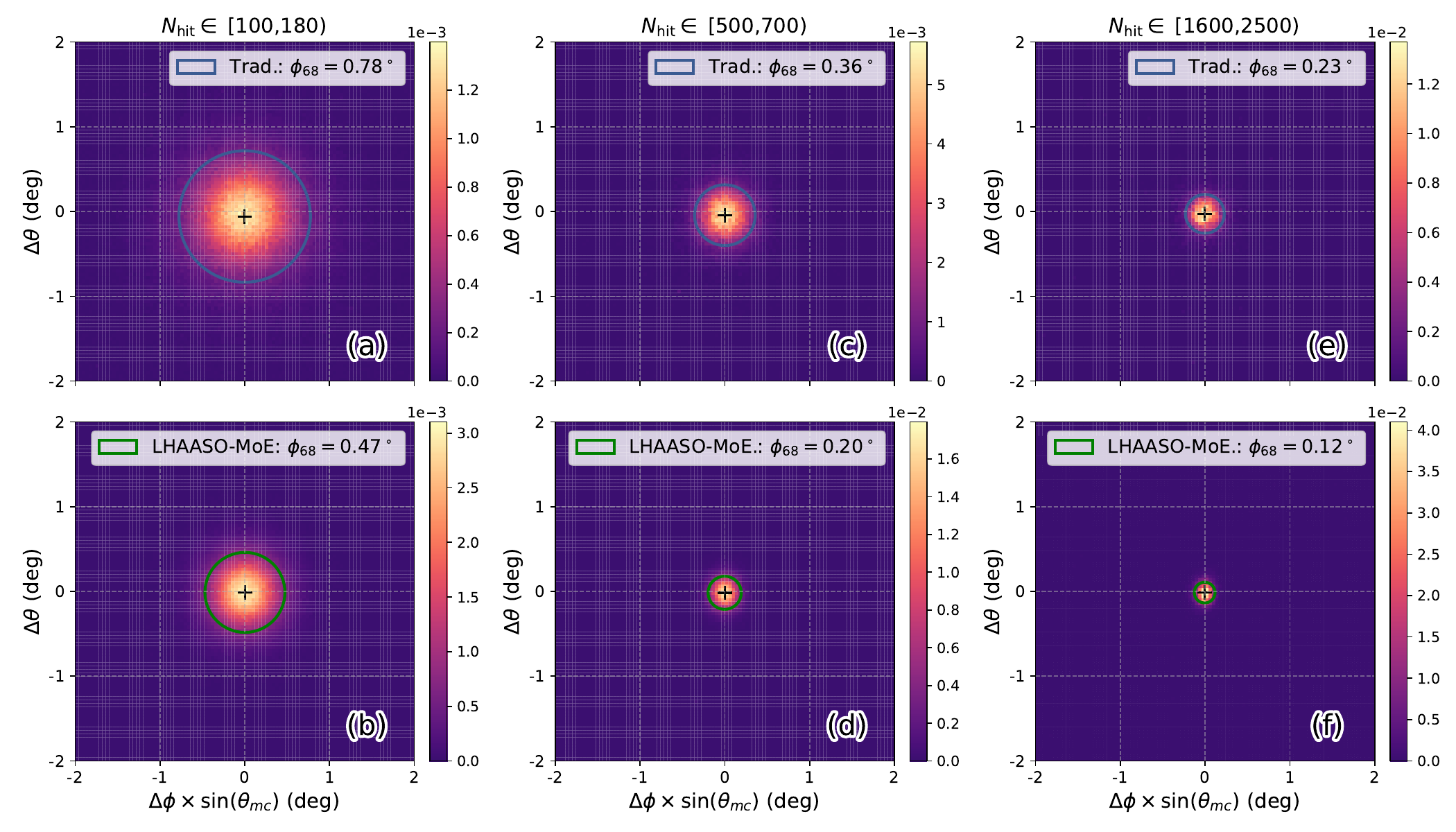}
    \caption{
    Direction reconstruction performance in three representative $N_{\rm hit}$ intervals: The top and bottom rows show the two-dimensional distributions of angular residuals, \(\Delta\phi \times \sin\theta_{\mathrm{mc}}\) versus \(\Delta\theta\), between the true and reconstructed directions obtained with the traditional method and LHAASO-MoE, respectively. The columns correspond to \(N_{\mathrm{hit}}\in[100,180)\), \([500,700)\), and \([1600,2500)\). The circles indicate the \(68.3\%\) containment angular resolution \(\phi_{68}\), and the crosses mark the centers obtained from weighted-likelihood fits assuming a Gaussian.
    }
    \label{fig:ang_tp_displa_weight_red}
\end{figure}

\begin{figure}
    \centering
    \includegraphics[width=1\linewidth]{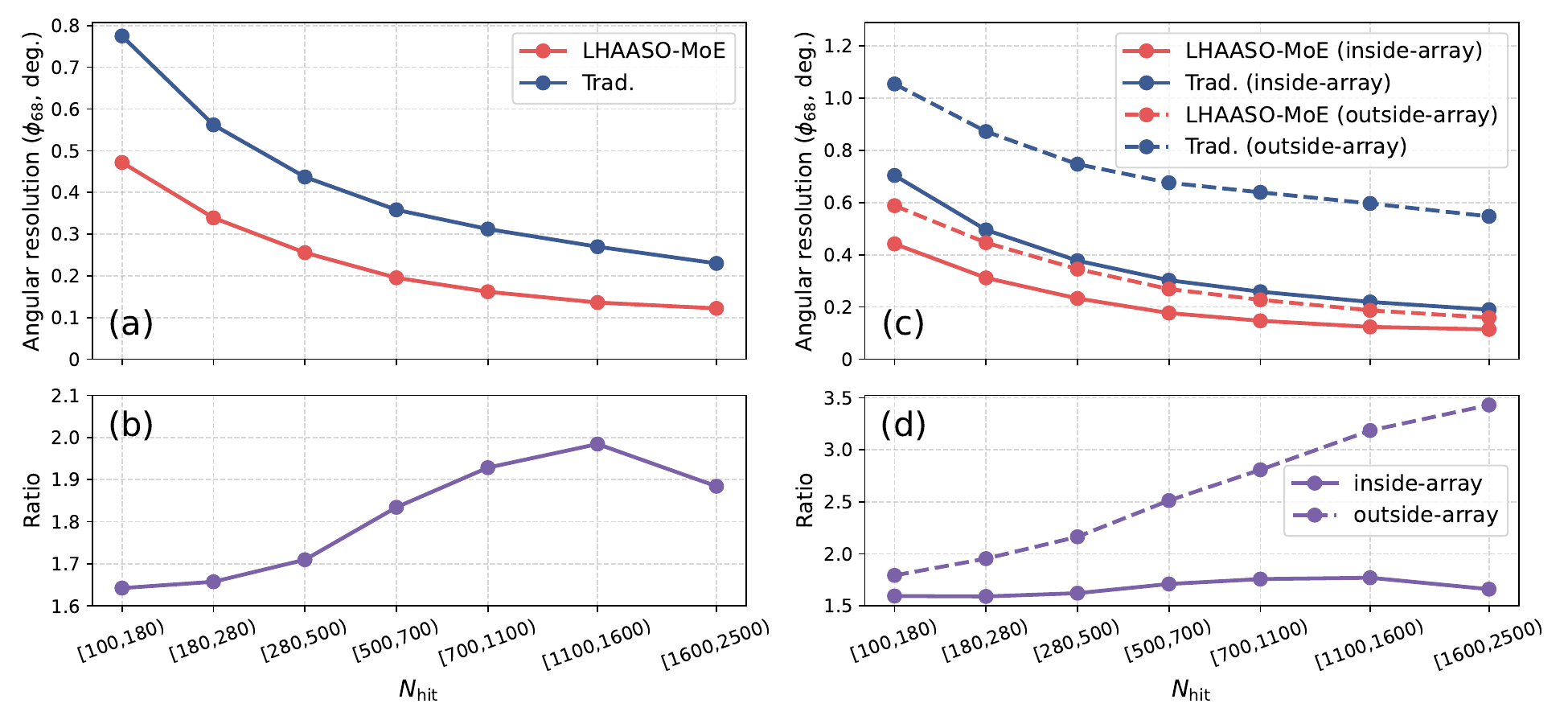}
    \caption{The direction reconstruction performance of LHAASO-MoE across different $N_{\rm hit}$ intervals: 
    (a) $\it{\phi}_{\rm{68}}$. 
    (b) Ratio of $\it{\phi}_{\rm{68}}$. 
    (c) $\it{\phi}_{\rm{68}}$ for inside-array and outside-array events. 
    (d) $\it{\phi}_{\rm{68}}$ ratio 
    for inside-array and outside-array events.
    }
    \label{fig:ang_theta_nv_inoutArray}
\end{figure}
\begin{figure}
    \centering
    \includegraphics[width=\linewidth]{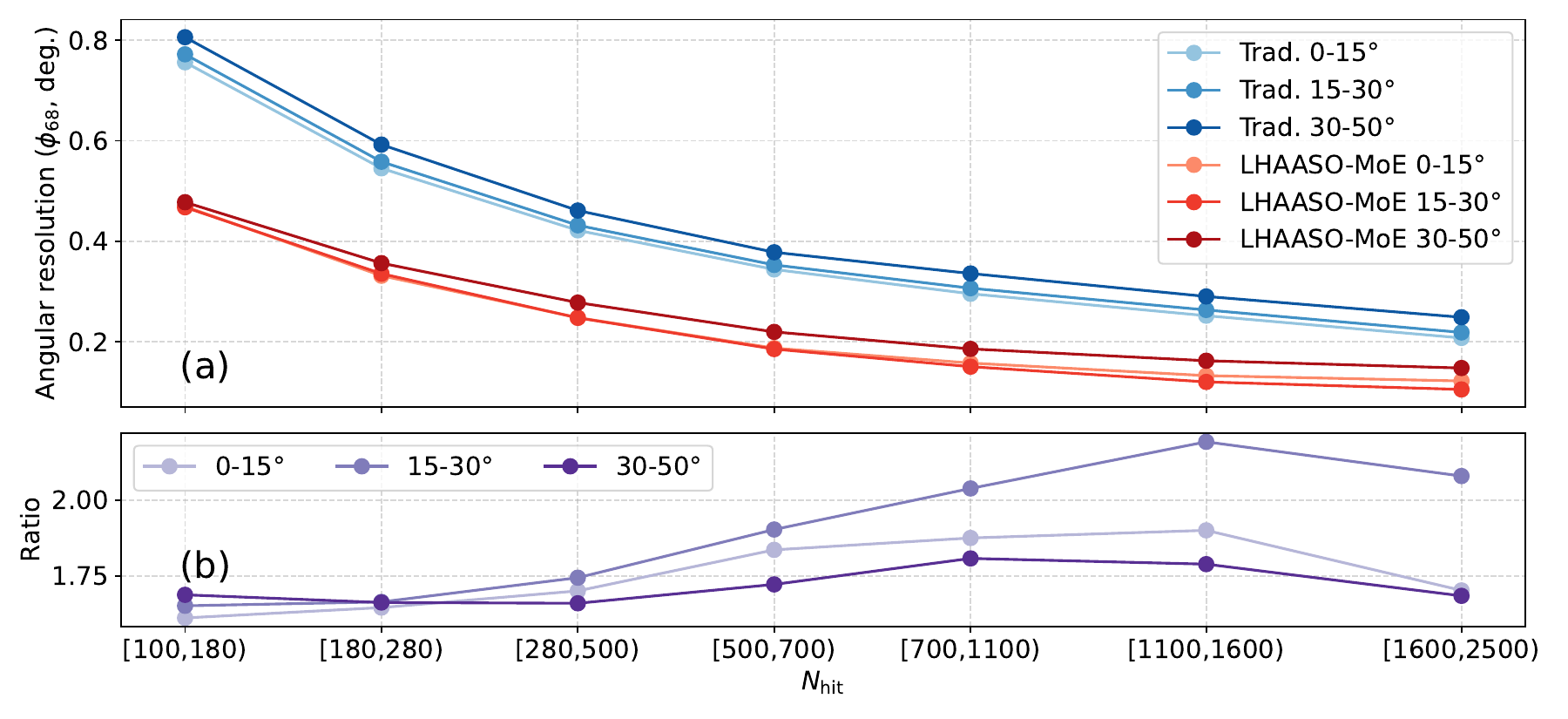}
    \caption{
    The direction reconstruction performance of LHAASO-MoE across different $N_{\rm hit}$ intervals and zenith-angle ranges: (a) $\it{\phi}_{\rm{68}}$. 
    (b) Ratio of $\it{\phi}_{\rm{68}}$. 
    }
    \label{fig:ang_theta_diff}
\end{figure}
\begin{figure}
    \centering
    \includegraphics[width=\linewidth]{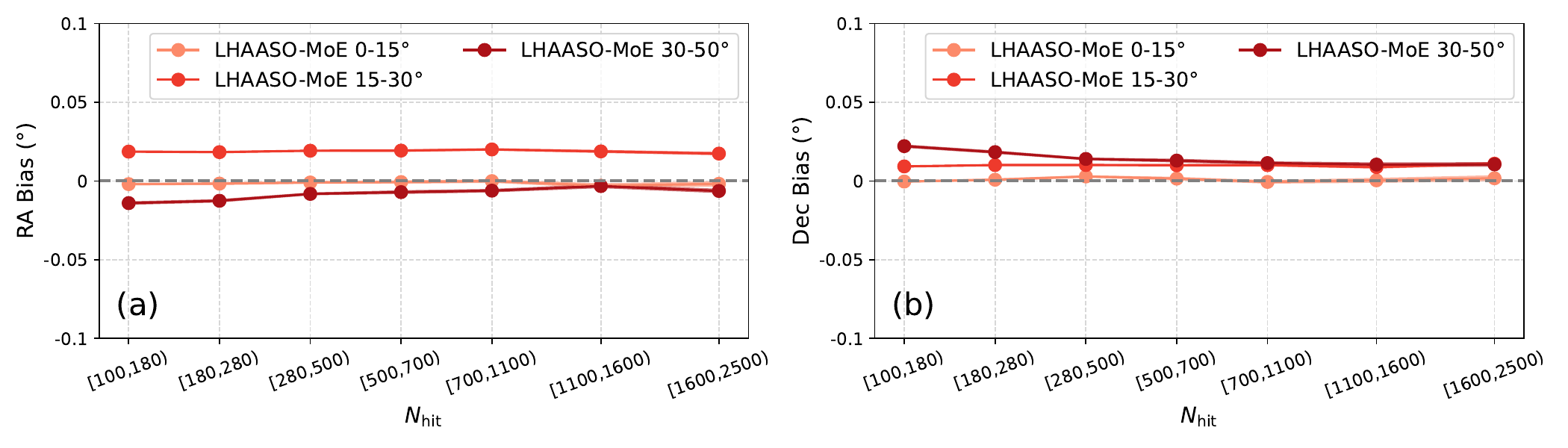}
    \caption{
    Systematic direction  reconstruction offsets in RA and Dec as a function of $N_{\rm hit}$ and zenith angle.
    }
    \label{fig:ang_ra_dec_bias}
\end{figure}

The angular resolution \(\phi_{68}\) is defined following \cite{Aharonian_Performance_2021} as the angular separation between the reconstructed and true directions within the containment region that contains \(68.3\%\) of the events.
Figure~\ref{fig:ang_tp_displa_weight_red} shows the spatial distribution of the angular separation between the true and reconstructed directions for three representative \(N_{\mathrm{hit}}\) ranges, while Figure~\ref{fig:ang_theta_nv_inoutArray} provides a comprehensive comparison between LHAASO-MoE and the traditional method across different \(N_{\mathrm{hit}}\) ranges.
Furthermore, the performance at different zenith angles is examined in Figures~\ref{fig:ang_theta_diff} and~\ref{fig:ang_ra_dec_bias}.

Across all three \(N_{\mathrm{hit}}\) ranges in Figure~\ref{fig:ang_tp_displa_weight_red}, LHAASO-MoE consistently yields a smaller \(\phi_{68}\) than the traditional method, indicating improved angular resolution. In addition, the centers obtained from weighted-likelihood fits assuming a Gaussian are very close to \((0,0)\), indicating negligible systematic bias in the LHAASO-MoE direction reconstruction.

Because the point-like source sensitivity $S$ scales as $S \propto 1/\phi_{68}$, the angular-resolution improvement factor is defined as the ratio of the traditional method's angular resolution to that of LHAASO-MoE. 
Figure~\ref{fig:ang_theta_nv_inoutArray}(a,b) shows that LHAASO-MoE maintains a relative performance above 1.6 across the full $N_{\rm hit}$ range, with the improvement increasing at large $N_{\rm hit}$.  
Events are classified as 
inside-array 
or 
outside-array
according to whether their true core positions lie within the detector array. 
As shown in Figure~\ref{fig:ang_theta_nv_inoutArray}(c,d), the traditional method exhibits poor performance for outside-array events, whereas LHAASO-MoE maintains stable reconstruction performance for both event categories. The relative performance exceeds 1.5 for both categories and reaches approximately 3.5 for outside-array events in the high-energy regime, indicating robust reconstruction near the detector boundary.

Figure~\ref{fig:ang_theta_diff} shows the variation of the angular resolution of the two reconstruction methods across different zenith-angle and $N_{\rm hit}$ ranges. 
As observed in Figure~\ref{fig:ang_theta_diff}(a), both LHAASO-MoE and the traditional method generally exhibit poorer angular resolution for events with large zenith angles across most $N_{\rm hit}$ intervals. 
This indicates that direction reconstruction is particularly challenging for events with large zenith angles.
The relative performance of the two methods also exhibits a dependence on the zenith angle, as illustrated in Figure~\ref{fig:ang_theta_diff}(b). With increasing $N_{\rm hit}$, LHAASO-MoE achieves great improvements over the traditional method at small zenith angles. This may be attributed to the predominance of small-zenith-angle events in the training data. 
The true and reconstructed directions are then transformed into equatorial coordinates (right ascension RA and declination Dec) to examine the systematic reconstruction offsets along the two coordinate directions, as shown in Figure~\ref{fig:ang_ra_dec_bias}. 
Overall, events in the largest zenith-angle range exhibit somewhat pronounced offsets in both RA and Dec, suggesting a mild systematic bias in directional reconstruction.


\section{Summary}\label{sec:conclu}

Very-high-energy (VHE) gamma rays open a direct window on the most energetic processes in the Universe, but their observation with ground-based water Cherenkov arrays is limited in practice by sparse sampling: only a fraction of the secondary shower particles reaches the detector, and hadronic cascades substantially outnumber the gamma-ray signal. Conventional analyses compress each event into a small set of hand-crafted observables and fit a prescribed shower-front template; this discards part of the hit-level information and can become less reliable when the shower core lies near or beyond the array edge.

LHAASO-MoE is built to learn directly from the hit-level detector response while respecting physical expectations about the shower. Instead of treating the event as an image to be classified, it connects the observed hit pattern to the underlying development of the cascade, using relative hit geometry, the radial dependence of the lateral distribution, and the energy scale as inductive biases. In this way, the model is encouraged to recover shower physics that is otherwise partly lost in sparse ground-level sampling.

In simulated LHAASO-WCDA events, this approach yields a hadronic suppression about 2.5 times stronger than the traditional method at matched gamma-ray efficiency, and reduces the angular resolution $\phi_{68}$ by factors of 1.6--2.0. The improvement does not require the shower core to be contained within the array: events with cores outside are reconstructed with comparable gain, and the directional residuals show no appreciable systematic offset. Because the point-source sensitivity scales as $S \propto Q_{\textrm{factor}}/\phi_{68}$, these gains translate directly into increased effective exposure and detection significance for weak and transient VHE sources, which is central to the wide-field survey and time-domain science of LHAASO-WCDA.

More generally, this work shows that embedding physical priors as inductive biases allows learning to extract hit-level information that hand-designed observables miss, a strategy likely to be relevant to other sparse-sampling detectors and observation-driven fields. Future work will aim to reduce the reliance on engineered inputs, develop lightweight models for real-time operation, and validate the approach on observational data.

\section{Acknowledgments}
We thank the LHAASO experiment for providing the simulated data used in this work. We are grateful to Manqi Ruan and Chenyuan Xu for their constructive suggestions during the preparation of this manuscript. We also gratefully acknowledge the continued support provided by the Chengdu Management Committee of Tianfu New Area for research based on LHAASO data.

\begin{appendices}

\section{Model Architecture Details} \label{apdx:modelarc}

As a supplement to the details presented in the main text, this section provides a detailed description of the working principles of RoPE and MoE, as well as the model training strategy, in Sections \ref{apdx:rope}--\ref{apdx:trainstra}, respectively.

\subsection{RoPE}\label{apdx:rope}

Taking $x_m$ and $x_n$ as examples, $x_m$ denotes the $m$-th hit located at position $(p_m^x,p_m^y)$, while $x_n$ is defined analogously. The input features $x_m$ and $x_n$ are projected into the query and key spaces, yielding the query vector $q_m$ and key vector $k_n$, respectively. In the conventional self-attention mechanism, the scaled dot product $\frac{q_m k_n^T}{\sqrt{d}}$ is calculated to obtain the attention score between the $m$-th and $n$-th hits, where $d$ denotes the dimension of the query and key vectors. The resulting attention score characterizes the relevance of the $n$-th hit to the representation update of the $m$-th hit.

However, in the 2D RoPE mechanism, the query vector $q_m$ and key vector $k_n$ are rotated counterclockwise in the complex plane by angles $(\theta^x p_m^x+\theta^y p_m^y)$ and $(\theta^x p_n^x+\theta^y p_n^y)$, respectively, where $\theta^x$ and $\theta^y$ denote the rotation frequencies associated with the x- and y-directions. The attention score is then recalculated using the rotated query and key representations, which can be formulated as Eqs.~\eqref{eq:a1}–\eqref{eq:a6}.
\begin{align}
q_m=x_mW_q,~~ k_n&=x_nW_k,~~ v_n=x_nW_v,\label{eq:a1}\\
q_m'&=q_me^i(\theta^xp_m^x+\theta^yp_m^y),\label{eq:a2} \\
k_n'&=k_ne^i(\theta^xp_n^x+\theta^yp_n^y),\label{eq:a3}\\  
A_{(m,n)}=\frac{Re[q_m'(k_n')^*]}{\sqrt{d}}&=\frac{Re[q_mk_n^*e^{i(\theta^x(p_m^x - p_n^x)+\theta^y(p_m^y - p_n^y))} ]}{\sqrt{d}},\label{eq:a4} \\
\alpha_{(m,n)}&=\frac{exp(A_{(m,n)})}{\sum_{j=1}^Nexp(A_{(m,j)})},\label{eq:a5} \\
h_m&=\sum_{n=1}^{N}\alpha_{(m,n)}v_n, \label{eq:a6}
\end{align}
where $Re[\cdot]$ denotes the real part of a complex-valued number, and $k_n^*$ represents the complex conjugate of $k_n$, $\{W_q,W_k,W_v\} \subset \mathbb{R}^{d\times d} $, $N=3120$ is the number of input tokens, and $h_m$ denotes the updated representation of the $m$-th hit.

As indicated by the equation, the relative positions between hits influence the attention scores. Consequently, the representation of each hit can aggregate information from other hits while taking their spatial relationships into account. 
Although RoPE encodes relative positional relationships among hits, absolute positional encoding (APE) is retained to provide global spatial information, allowing the model to distinguish hits located near the boundary of the water pool.

\subsection{MoE}\label{apdx:MoE}

Through the gating mechanism, each token is assigned to multiple designated experts. After being processed by the selected experts, the token features are aggregated and updated using the corresponding gating weights. This process can be formulated as Eqs.~\eqref{eq:a7}–\eqref{eq:a11}.

\begin{align}
\mathcal{E}_m&= \operatorname{TopK}\!\left(h_m W_r\right),\label{eq:a7} \\
g_m&= \operatorname{Softmax}\!\left(\mathcal{E}_m\right),\label{eq:a8} \\
z_m&= \sum_{e\in\mathcal{E}_m} g_{(m,e)} f_e(h_m),\label{eq:a9} \\
\bar{g} &= \operatorname{Mean}\!\left(\operatorname{Softmax}(H W_r)\right),\label{eq:a10} \\
\mathcal{L}_{\mathrm{balance}}&= \bar{g}\log_{10}\bar{g},\label{eq:a11}
\end{align}
where $f_e$ represents the $e$-th expert, $W_r \in \mathbb{R}^{d\times d}$  is the learnable routing matrix, and $H$ denotes the feature representations of all tokens. Through the routing mechanism, each token is dynamically assigned to corresponding expert branches based on its representation, with the corresponding gating weights determined by $g_m$. This mechanism enables different experts to specialize in distinct feature patterns, thereby facilitating implicit grouping of tokens and specialized feature learning. During training, the load-balancing loss $\mathcal{L}_{balance}$ is introduced to prevent the routing mechanism from assigning most tokens to a small subset of experts while leaving the remaining experts under-utilized. This constraint promotes a more balanced utilization of the experts, improves computational efficiency, and enhances the generalization capability of the model.

\subsection{Training Strategy}\label{apdx:trainstra}

The proposed model was optimized using the AdamW optimizer with an initial learning rate of $10^{-4}$ and a weight decay of  $10^{-5}$.
The model was trained for 30 epochs with a batch size of 64, 
and trainable parameters were initialized using a truncated normal distribution with a standard deviation of 0.02.
All experiments were conducted on 8 NVIDIA H100 GPUs using distributed data parallel (DDP) training. 
FP16 mixed-precision training was employed throughout the training process to improve computational efficiency and reduce GPU memory consumption.

The training objectives of the two tasks are explained as follows:
The background rejection task loss \(\mathcal{L}_{\mathrm{gp}}\) comprises three components: 
the cross-entropy loss $\mathcal{L}_{\mathrm{ce}}$ for gamma/hadron classification, 
the load-balancing loss $\mathcal{L}_{\mathrm{balance}}$ to promote balanced expert utilization in the MoE routing mechanism, 
and the energy reconstruction loss $\mathcal{L}_{\mathrm{ene}}$,
which provides additional supervision for learning physically informative shower representations.
The direction reconstruction task loss \(\mathcal{L}_{\mathrm{ang}}\) is defined as the MSE between the reconstructed and true directions and load-balancing loss $\mathcal{L}_{\mathrm{balance}}$.
These losses are defined as  Eqs.~\eqref{eq:a12}–\eqref{eq:a15}.
\begin{align}
\mathcal{L}_{\mathrm{ce}} &= \operatorname{CrossEntropy}(\mathrm{pred},\mathrm{label}),\label{eq:a12}\\
\mathcal{L}_{\mathrm{ene}}&=\operatorname{MSE}\left(\log_{10} E_{\mathrm{rec}},\log_{10}E_{\mathrm{true}}\right),\label{eq:a13} \\
\mathcal{L}_{\mathrm{gp}} &=\mathcal{L}_{\mathrm{ce}}+\alpha\mathcal{L}_{\mathrm{balance}}+\beta\mathcal{L}_{\mathrm{ene}},\label{eq:a14} \\
\mathcal{L}_{\mathrm{ang}} &= \operatorname{MSE}\left( \vec{u}_{\mathrm{rec}},\vec{u}_{\mathrm{true}}\right)+\alpha\mathcal{L}_{\mathrm{balance}},\label{eq:a15}
\end{align}
where $\alpha$ and $\beta$ are weighting coefficients, set to 0.01 and 1, respectively. $\vec{u}$ denotes the arrival direction of an event.

\section{Ablation Study} \label{apdx:ablation}

The ablation study is conducted to evaluate the effectiveness of each key component in LHAASO-MoE, and the results are presented in Table \ref{tab:ablation}. The Base model is adopted as the baseline, and different modules are progressively incorporated for comparative analysis. Specifically, ``+RoPE" denotes the introduction of 2D Rotary Position Embedding; ``+MoE" represents the integration of the Mixture-of-Experts module; and ``+Ene" indicates the addition of an auxiliary energy reconstruction task.

These results demonstrate the effectiveness of the proposed modules, both individually and in combination, particularly for low- and intermediate-$N_{\rm hit}$ events.
Incorporating all three modules yields the best overall performance, highlighting their complementary contributions.
Since these events constitute the majority of the Validation Set, the resulting improvements have a substantial impact on the overall performance.
For large-$N_{\rm hit}$ events, the $Q$-factor remains at a relatively high level both before and after the introduction of the different modules. 
The statistical fluctuations in this regime are mainly due to the limited number of events.

\begin{table}[h]
 \caption{The ablation analysis of LHAASO-MoE for the background rejection task. }
    \label{tab:ablation}
  \begin{tabular*}{\textwidth}{@{\extracolsep\fill}lcccc}
        \toprule [1pt]
        Method   & [100,180) &[180,280) & [280,500) & [500,700)\\
        \cmidrule(rl){1-5}
        Base Model       & $4.55_{\pm 0.02}$    & $8.90_{\pm 0.06}$ & $16.95_{\pm 0.35}$  & $68.37_{\pm 24.31}$ \\
        \cmidrule(rl){1-5}
        +RoPE   & $4.66_{\pm 0.02}\uparrow$   & $9.12_{\pm 0.10}\uparrow$   & $17.39_{\pm 0.56}\uparrow$  & $53.71_{\pm 8.46}$ \\
        +MoE    & $4.55_{\pm 0.02}$ & $9.04_{\pm 0.09}\uparrow$   &   $17.12_{\pm 0.58}\uparrow$    & $\mathbf{80.25}_{\pm 16.42}\uparrow$  \\
        +Ene   & $4.63_{\pm 0.02}\uparrow$  &$9.04_{\pm 0.09} \uparrow$ &  $17.43_{\pm 0.43}\uparrow$    &$76.07_{\pm 10.86}\uparrow$ \\
         \cmidrule(rl){1-5}
        +RoPE+MoE & $4.64_{\pm 0.03}$ & $9.19_{\pm 0.05}\uparrow$  & $18.04_{\pm 0.75}\uparrow$  &$57.35_{\pm 15.09}$   \\
        +RoPE+Ene & $\mathbf{4.74}_{\pm 0.02}\uparrow$  & $9.44_{\pm 0.14}\uparrow $ & $\mathbf{18.65}_{\pm 0.29}\uparrow$    &$56.76_{\pm 5.76}$ \\
        +MoE+RoPE+Ene &$4.73_{\pm 0.02}\uparrow$ & $\mathbf{9.47}_{\pm 0.12}\uparrow$ & $18.48_{\pm 0.88}\uparrow$   &$62.10_{\pm 10.34}$ \\
        \toprule [1pt]
         Method   & [700,1100) & [1100,1600) & [1600,2500) &- \\
        \cmidrule(rl){1-5}
        Base Model      & $94.08_{\pm 33.38}$ & $113.25_{\pm 30.17}$ &$90.48_{\pm 30.87}$ &- \\
        \cmidrule(rl){1-5}
        +RoPE   & $47.78_{\pm 7.17}$ &$82.58_{\pm 28.97}$ &$80.46_{\pm 18.50}$  &- \\
        +MoE   &$\mathbf{123.49}_{\pm 28.87}\uparrow$  &$124.17_{\pm 26.95}\uparrow$  &$96.60_{\pm 25.96}\uparrow$  & -\\
        +Ene    &$123.12_{\pm 24.14}\uparrow$  &$140.05_{\pm 24.77}\uparrow$ &$89.24_{\pm 11.67}$ &- \\
         \cmidrule(rl){1-5}
        +RoPE+MoE & $88.67_{\pm 36.62}$  & $\mathbf{143.27}_{\pm 13.74}\uparrow$  & $115.44_{\pm 26.15}\uparrow$  &- \\
        +RoPE+Ene & $109.45_{\pm 22.87}$ &$129.15_{\pm 29.68}$  &$\mathbf{117.48}_{\pm 24.84}\uparrow$ &- \\
        +MoE+RoPE+Ene & $108.35_{\pm 33.26}$  &$111.27_{\pm 23.26}$&$103.99_{\pm 31.78}\uparrow $ &- \\
        \bottomrule [1pt]
    \end{tabular*}
\footnotetext{Note: The numerical values represent the mean $\pm$ standard deviation of the $Q$-factors calculated from 10 bootstrap samples based on a single inference result. Besides, the $Q$-factors here are calculated using only the $\rm ValidSet_{b}$ and $\rm ValidSet_{\gamma}$ specified in Table~\ref{tab:datainfo}.
Bold values indicate the best performance, while upward arrows indicate values that exceed the maximum value of the upper region. }
\end{table}

\end{appendices}


\bibliography{lwuse4cpc}


\end{document}